\pdfoutput=1
\documentclass[aps,prb,reprint,superscriptaddress,longbibliography,floatfix,amsmath,amssymb]{revtex4-2}

\usepackage{graphicx}
\usepackage{dcolumn}
\usepackage{bm}
\graphicspath{{figures_main/}{figures_SI/}}

\begin{document}

\title{Suppressing Long-Range Metal-Induced Spin Quenching in Molecular Spin Heterostructures}

\author{Franklin H. Cho}\thanks{These authors contributed equally to this work.}
\affiliation{Center for Quantum Nanoscience (QNS), Institute for Basic Science (IBS), Seoul, Republic of Korea}
\affiliation{Ewha Womans University, Seoul, Republic of Korea}
\author{Kevin Liz\'arraga}\thanks{These authors contributed equally to this work.}
\affiliation{Center for Quantum Nanoscience (QNS), Institute for Basic Science (IBS), Seoul, Republic of Korea}
\affiliation{Ewha Womans University, Seoul, Republic of Korea}
\author{Dan-Chi Nguyen}
\affiliation{Center for Quantum Nanoscience (QNS), Institute for Basic Science (IBS), Seoul, Republic of Korea}
\affiliation{Department of Physics, Ewha Womans University, Seoul, Republic of Korea}
\author{Soyoung Oh}
\affiliation{Center for Quantum Nanoscience (QNS), Institute for Basic Science (IBS), Seoul, Republic of Korea}
\affiliation{Department of Physics, Ewha Womans University, Seoul, Republic of Korea}
\affiliation{Department of Physics, University of Oxford, Oxford, United Kingdom}
\author{Jinjoo Lee}
\affiliation{Center for Quantum Nanoscience (QNS), Institute for Basic Science (IBS), Seoul, Republic of Korea}
\affiliation{Department of Physics, Ewha Womans University, Seoul, Republic of Korea}
\author{Robert Ranecki}
\affiliation{Center for Quantum Nanoscience (QNS), Institute for Basic Science (IBS), Seoul, Republic of Korea}
\affiliation{Ewha Womans University, Seoul, Republic of Korea}
\author{Caroline Hommel}
\affiliation{Center for Quantum Nanoscience (QNS), Institute for Basic Science (IBS), Seoul, Republic of Korea}
\affiliation{Ewha Womans University, Seoul, Republic of Korea}
\author{Pierre Josse}
\affiliation{Center for Quantum Nanoscience (QNS), Institute for Basic Science (IBS), Seoul, Republic of Korea}
\affiliation{Ewha Womans University, Seoul, Republic of Korea}
\author{We-hyo Soe}
\affiliation{Center for Quantum Nanoscience (QNS), Institute for Basic Science (IBS), Seoul, Republic of Korea}
\affiliation{Ewha Womans University, Seoul, Republic of Korea}
\author{Lukas Spree}
\affiliation{Center for Quantum Nanoscience (QNS), Institute for Basic Science (IBS), Seoul, Republic of Korea}
\affiliation{Ewha Womans University, Seoul, Republic of Korea}
\author{Christoph Wolf}\email[Corresponding author: ]{wolf.christoph@qns.science}
\affiliation{Center for Quantum Nanoscience (QNS), Institute for Basic Science (IBS), Seoul, Republic of Korea}
\affiliation{Ewha Womans University, Seoul, Republic of Korea}
\author{Fabio Donati}\email[Corresponding author: ]{donati.fabio@qns.science}
\affiliation{Center for Quantum Nanoscience (QNS), Institute for Basic Science (IBS), Seoul, Republic of Korea}
\affiliation{Department of Physics, Ewha Womans University, Seoul, Republic of Korea}

\date{\today}

\begin{abstract}
Integrating molecular spins into spintronic and quantum devices often requires vertical architectures that place them between metal electrodes. However, metal proximity can alter or even quench molecular spins, and how this affects extended molecular films remains largely unexplored. Here, this issue is addressed by directly probing the spins of yttrium phthalocyanine double-decker (YPc$_2$) vertical heterostructures grown in ultra-high vacuum on a Cu(111) microstrip resonator. Surface-sensitive electron spin resonance reveals a complete quenching of the YPc$_2$ spins in films as thick as 15 monolayers ($\approx$10~nm), far beyond the reach of interfacial hybridization. Conversely, five or more monolayers of diamagnetic zinc phthalocyanine (ZnPc) between Cu and YPc$_2$ preserve the spins of all YPc$_2$ layers. Similar effects occur upon deposition of a Cu top layer, as in the fabrication of a top electrode. Density functional theory and machine-learning force-field simulations reveal that Cu atoms diffusing from the metal into the film quench the radicals by charge transfer, a process that ZnPc hinders by raising the diffusion barrier. These findings indicate that preserving molecular spins, a prerequisite for their integration into functional spintronic and quantum devices, requires engineering interfaces that control not only the electronic coupling but also metal diffusion.
\end{abstract}


\maketitle

\section{Introduction}

Molecular spins are promising building blocks for spintronic and quantum devices, as the rational design of their ligands allows tailoring both their mutual interactions and their environment~\cite{GaitaArino2019,Atzori2019,Coronado2020}. Their integration into solid-state devices, however, requires interfacing them with metallic electrodes. In lateral architectures, a single molecule is contacted between two electrodes of an electromigrated break junction, forming a single-molecule transistor~\cite{Vincent2012,Thiele2014,Godfrin2017}, or molecules are grafted onto a conducting carbon nanotube across two electrodes~\cite{Urdampilleta2011}. In vertical stacks, the molecular layer is sandwiched between a bottom and a top electrode~\cite{Xiong2004,Barraud2010,Kavand2025}. Scanning tunneling microscopy (STM) reproduces this vertical configuration at the single-molecule level, with the tip acting as the top electrode~\cite{Willke2021,Zhang2022,Kawaguchi2023,Kovarik2024}. In all these architectures, electrical access and spin lifetime set conflicting requirements: efficient access requires the spins to be coupled to the electrodes, whereas long lifetimes require the spins to be decoupled from the metal~\cite{Wackerlin2016,Noh2023}.

The interaction with a metal can profoundly alter the molecular spin. Depending on the substrate, the molecule--metal interaction ranges from an integer charge transfer to hybridization and to screening, or even complete quenching of the unpaired electron~\cite{Hollerer2017,Barhoumi2019,Komeda2011,Low2019,Noh2023,Oh2025}. Scattering with the conduction electrons of the metal also shortens the spin lifetime of surface-adsorbed molecules~\cite{Wackerlin2016}. These effects can be mitigated by inserting a decoupling layer between the molecules and the metal. Thin insulating films such as MgO efficiently protect the magnetic states of molecules~\cite{Wackerlin2016,Studniarek2019}, but oxide films can present a high density of defects and irregular growth~\cite{Pal2014}. Moreover, the weak interaction between molecules and insulating surfaces often leads to dewetting and three-dimensional islands rather than ordered molecular layers~\cite{HoffmannVogel2017,Maier2021}. Diamagnetic molecular layers provide an alternative, as they have been shown to electronically decouple the spin-carrying molecules while templating their ordered growth~\cite{Oh2025,Noh2023}. In such hybrid structures, however, intermolecular and molecule--metal interactions compete in determining the resulting spin configuration~\cite{Barhoumi2019,Oh2025,Noh2023,Branzoli2011}, which calls for great care in the design of the molecular decoupling layer.

A key question for device integration is therefore how thin the decoupling layer can be made while still preserving the molecular spins, since every additional layer weakens the electrical coupling to the electrodes. For the yttrium phthalocyanine double-decker (YPc$_2$), which hosts an $S$=1/2 radical delocalized over its two ligands~\cite{Komijani2018,Boudalis2021}, STM showed that its radical character is suppressed on Cu(111), and that on two to three layers of diamagnetic ZnPc its density of states shows a splitting of the highest occupied orbital assigned to the radical~\cite{Oh2025}. These measurements, however, inferred the spin from spectroscopic signatures of individual molecules, leaving open how the spin properties evolve in thicker films. Moreover, local probes focus on selected surface areas, whereas realistic devices rely on extended films, where disorder, domain boundaries and substrate defects come into play.

In such films, metal atoms provide an additional mechanism of interaction: substrate adatoms can coordinate to adsorbed molecules and transfer charge to them~\cite{Noh2023,Ditze2012,Maksymovych2006}, and metal atoms deposited as top electrodes can penetrate into organic layers, depending on the metal reactivity and deposition conditions~\cite{Hirose1996,Durr2003,Kampen2004,Zhitenev2006,Kavand2025}. How these processes affect the spins of a molecular film, and which thickness of the decoupling layer is required to suppress them, have so far remained elusive. Addressing these questions requires measuring the spins of heterostructures with pristine interfaces, which is difficult with conventional ensemble electron spin resonance (ESR), where samples are exposed to air before the measurement.

In this work, we investigate the spin preservation in YPc$_2$ films interfaced with copper using a home-built ultra-high vacuum (UHV) ensemble ESR spectrometer operating at X-band, in which the clean single-crystalline metal surface is an integral part of the microwave resonator~\cite{Cho2024}. The molecules are sublimated in situ onto the Cu(111) surface of the microstrip line resonator, and the continuous-wave (CW) ESR signal is recorded after each deposition without exposing the molecular films to air, with a sensitivity sufficient to resolve the contribution of each molecular layer at room temperature. Since the signal integrates over the whole millimeter-sized film, including the step edges and defects of the metal surface underneath, this approach probes the molecule--metal interface as it occurs in a device. We find that the spins of YPc$_2$ films grown directly on Cu(111) are quenched up to a thickness of 15 monolayers (ML), well beyond the range of the electronic hybridization with the substrate, while a ZnPc buffer of 5~ML or more preserves the spins of all the YPc$_2$ layers grown on top. We also observe that Cu and Ag atoms deposited onto YPc$_2$ films similarly quench the molecular spins, whereas a ZnPc capping layer largely protects them. Density functional theory (DFT) and nudged elastic band (NEB) simulations with a machine-learning force field (MLFF) attribute the spin quenching to the reduction of YPc$_2$ by intercalated Cu atoms, and show that ZnPc raises the barrier for their diffusion into the YPc$_2$ film. Our results identify the diffusion of metal atoms as the factor setting the minimal thickness of the decoupling layer, a design principle for hybrid molecular spin devices with lateral and vertical electrodes.

\section{Results and Discussion}

\subsection{Layer-by-Layer ESR of YPc$_2$ Films on Cu(111)}

\begin{figure*}[ht]
	\hspace*{-0.005\textwidth}
	\centerline{\includegraphics[width=1.0\textwidth]{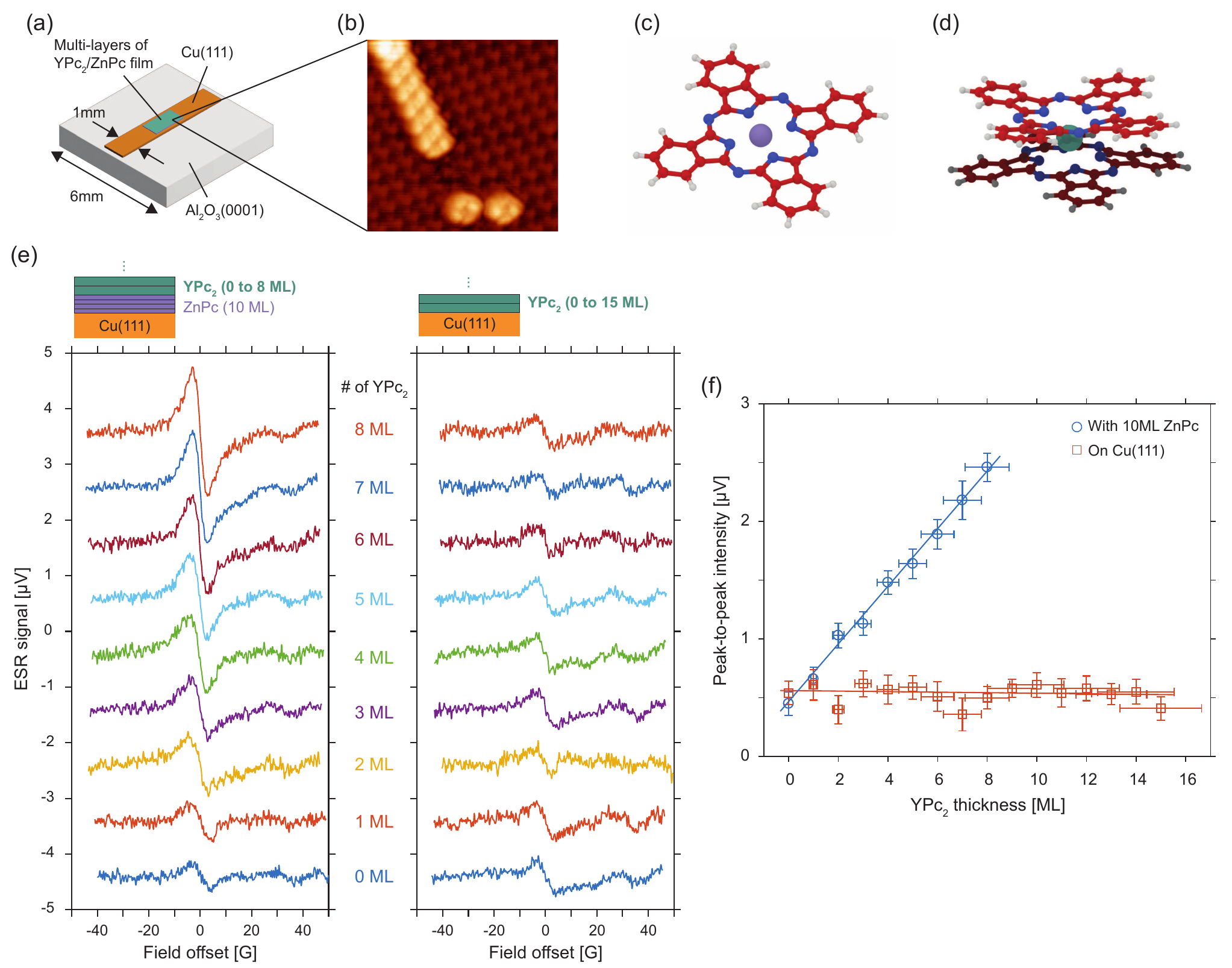}}
	\caption{\textbf{Layer-by-layer CW ESR of YPc$_2$ films on ZnPc/Cu(111) and on bare Cu(111).} (a) Schematic of the microstrip resonator, with the Cu(111) strip on Al$_2$O$_3$(0001) and the molecular film deposited at the center of the strip. (b) STM image ($20\times20$~nm$^2$, $V=2.1$~V, $I=$~30~pA) of YPc$_2$ on 2--3~ML ZnPc grown on a Cu(111) single crystal (taken with a separate STM setup). (c) Structures of ZnPc and (d) YPc$_2$; C, N, H, Zn, and Y atoms in red, blue, white, purple, and dark green, respectively. (e) CW ESR spectra recorded after each deposition step for YPc$_2$ on 10~ML ZnPc/Cu(111) (left) and on bare Cu(111) (right). The spectra are offset vertically and centered at the resonance field, which varies slightly between measurements with the tuning of the resonator. (f) Peak-to-peak CW ESR intensity as a function of the YPc$_2$ thickness for the two series. The horizontal/vertical error bars along the x/y-axis are obtained as described in Experimental Section, respectively, and the fits to linear function (slopes and y-intercepts given in the main text) are obtained by weighted least square method considering both error bars along the x/y-axis. All spectra were recorded at 300~K in X-band, with a sweep rate of 1~G/s and 400 averages.\label{fig1}}
\end{figure*}

The heterostructure investigated here represents the building block of a vertical molecular spin device: a Cu(111) electrode, a decoupling layer of diamagnetic ZnPc, and a film of paramagnetic YPc$_2$ molecules on top. We realize it directly on the ESR resonator, using the metal electrode itself as its conductor (Figure~\ref{fig1}a). The resonator is a half-wavelength ($\lambda$/2) microstrip line formed by a Cu(111) strip, approximately 3~$\mu$m thick, 5~mm long and 1~mm wide, epitaxially grown on a c-plane sapphire (Al$_2$O$_3$(0001)) substrate, with its fundamental resonance in the X-band~\cite{Cho2024}. A clean Cu(111) surface is obtained through an optimized preparation procedure (see Experimental Section), after which the resonator shows a typical quality factor of \textasciitilde100~\cite{Nguyen2026Resonator}. Figure~\ref{fig1}b shows the heterostructure at the molecular scale, imaged by a separate STM (see Experimental Section). On 2--3~ML of ZnPc, YPc$_2$ grows on top of the decoupling layer, starting from isolated molecules and short chains. ZnPc (Figure~\ref{fig1}c) is a planar, diamagnetic phthalocyanine (Pc) that grows in flat, ordered layers on Cu(111) and templates the flat adsorption of YPc$_2$~\cite{Oh2025}. YPc$_2$ (Figure~\ref{fig1}d) consists of a Y$^{3+}$ ion sandwiched between two Pc ligands, which host an unpaired electron in a $\pi$ orbital delocalized over both rings, resulting in an isotropic $S$=1/2 radical~\cite{Komijani2018,Boudalis2021,Cho2024}.

We build the molecular film layer by layer in UHV and measure its spins by ESR after each step. The molecules are sublimated in the preparation chamber onto a $2\times1$~mm$^2$ area at the center of the Cu(111) strip, where the microwave magnetic field is maximum. Coverages are given in ML, one ML corresponding to a closed layer of flat-lying molecules, and are calibrated in situ by Auger electron spectroscopy (AES) against STM and AES measurements on a Cu(111) single crystal in a separate setup (see Experimental Section). After the preparation, the resonator is transferred in UHV to the ESR measurement stage, where CW ESR spectra are acquired at room temperature. Since the microwave field of the microstrip also extends into the sapphire, the measurement detects both the spins of the molecular film and paramagnetic impurities in the substrate. After each experiment, the film is removed by annealing, which desorbs the molecules above the first layer, followed by a short sputtering that removes this residual layer. This restores a clean Cu(111) surface and allows the same resonator to be reused multiple times (see Experimental Section).

Figure~\ref{fig1}e shows the CW ESR spectra recorded while growing two different heterostructures. In the first one (left), we deposit 10~ML of ZnPc on the clean Cu(111) surface, well above the thickness required to decouple individual YPc$_2$ molecules~\cite{Oh2025}, and then add YPc$_2$ in steps of 1~ML up to 8~ML, recording a spectrum after each step without breaking the vacuum. Before the YPc$_2$ deposition (0~ML), the spectrum shows a weak line from paramagnetic impurities of the sapphire substrate. Upon YPc$_2$ deposition, a single line with a peak-to-peak width of \textasciitilde5~G grows steadily with the YPc$_2$ thickness and remains unchanged during the acquisition after each step, which lasts about 12~h. In the second heterostructure (right), YPc$_2$ is deposited directly onto the clean Cu(111) surface in steps of 1~ML up to 15~ML. Here, the spectra remain indistinguishable from the background spectrum of the bare resonator at all thicknesses.

Figure~\ref{fig1}f summarizes the two trends through the peak-to-peak ESR intensity as a function of the YPc$_2$ thickness. With the ZnPc layer, the intensity increases linearly with the YPc$_2$ thickness with a slope of 0.25$\pm$0.02~$\mu$V/ML and y-intercept of 0.45$\pm$0.07~$\mu$V, so  at 8~ML the intensity reaches about four times the background. Each YPc$_2$ layer therefore adds the same signal within the error, showing that the spins of all layers are preserved. The signal added by a single layer exceeds the scatter of the data, given by the standard deviation and fit (slope of $-$0.002$\pm$0.006~$\mu$V/ML and y-intercept of 0.56$\pm$0.05~$\mu$V) of the bare-Cu series, by a factor of about 5, which demonstrates sensitivity to the spins of each individual layer at room temperature. Without ZnPc, instead, the intensity stays at the background level within this scatter up to 15~ML. Since a single layer of paramagnetic YPc$_2$ anywhere in the film would be detectable, the spins are quenched throughout films as thick as 15~ML. This goes well beyond the local picture of spin quenching by hybridization with the substrate, which is expected to affect mainly the molecules in direct contact with the metal~\cite{Oh2025}, and points to an additional mechanism acting over the entire film.

\subsection{Minimal Thickness of the ZnPc Decoupling Layer}

\begin{figure*}[h!]
    \centering
	\hspace*{-0.015\textwidth}
	\includegraphics[width=0.8\textwidth]{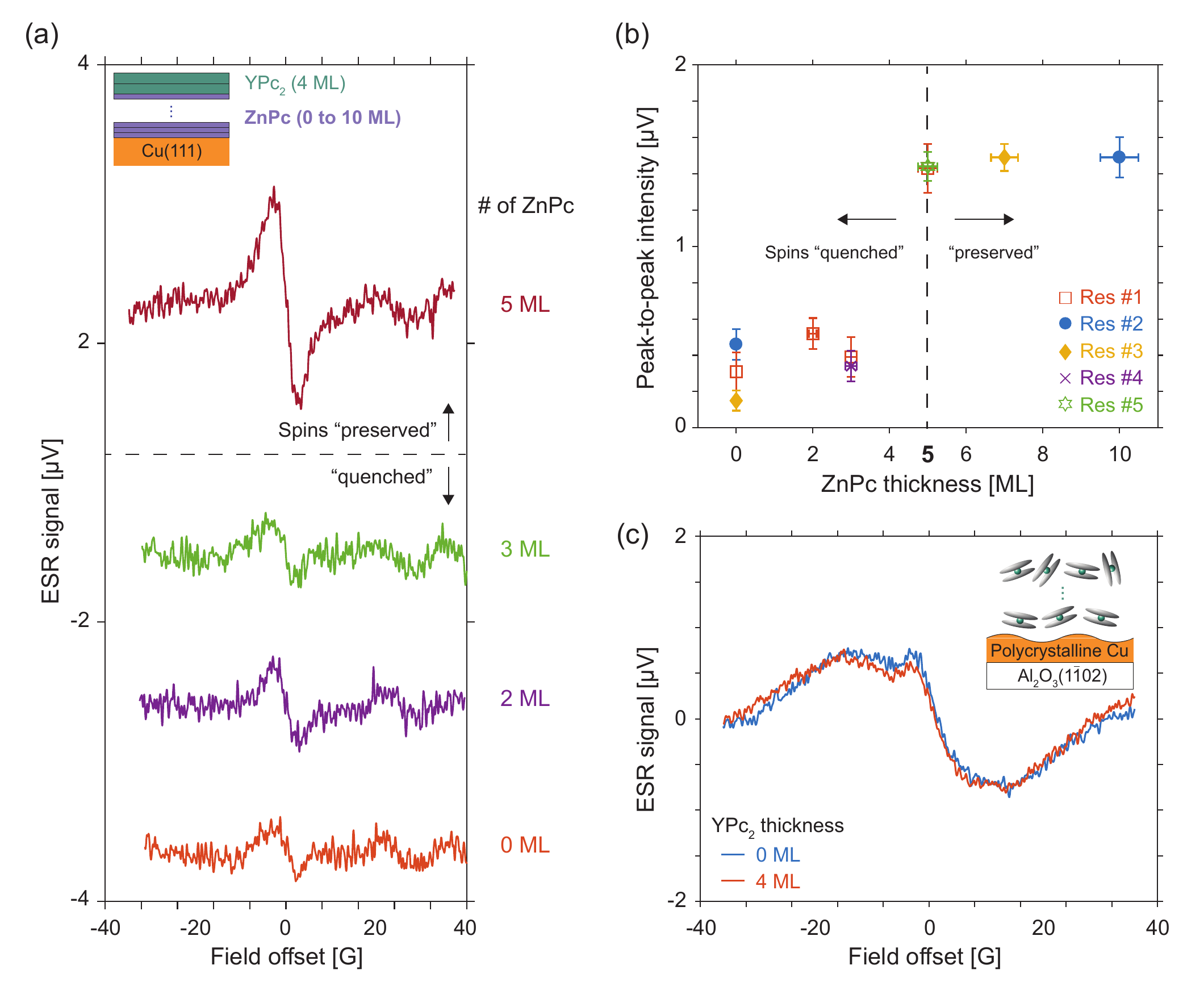}
	\caption{\textbf{Effect of the decoupling-layer thickness and of the film structure on the YPc$_2$ spins.} (a) CW ESR spectra of 4~ML of YPc$_2$ deposited on 0, 2, 3 and 5~ML of ZnPc on Cu(111), prepared on Res~\#1. The spectra are offset vertically and centered at the resonance field. (b) Peak-to-peak CW ESR intensity as a function of the ZnPc thickness for ten YPc$_2$/ZnPc heterostructures prepared on five resonators (Res~\#1--5). Symbol colors indicate the resonator, and the dashed line separates quenched and preserved spins. The horizontal/vertical error bars along the x/y-axis are obtained as described in Experimental Section, respectively. (c) CW ESR spectra of a resonator with a polycrystalline Cu strip on Al$_2$O$_3$(1$\bar{1}$02), before (0~ML) and after the deposition of 4~ML of YPc$_2$ directly on the polycrystalline Cu. All spectra were recorded at 300~K in X-band, with a sweep rate of 1~G/s and 400 averages. \label{fig2}}
\end{figure*}

For device applications, the decoupling layer should be as thin as possible, since its thickness sets the distance between the spins and the electrode and thereby the efficiency of the electrical access. To determine the minimal ZnPc thickness that preserves the YPc$_2$ spins, we grow 4~ML of YPc$_2$ on ZnPc layers between 2 and 10~ML thick, and directly on Cu(111) as a reference. We do not consider thinner ZnPc layers, since YPc$_2$ deposited on 1~ML of ZnPc embeds into it and adsorbs directly on Cu(111), where its electronic structure is close to that on the bare metal, whereas no embedding was observed on 2~ML of ZnPc or more~\cite{Oh2025}. We prepare ten such heterostructures on five resonators (Res~\#1--5), each on a freshly cleaned Cu(111) surface, which also tests the reproducibility from one resonator to the other.

Figure~\ref{fig2}a shows the ESR spectra of four heterostructures prepared on Res~\#1. With 5~ML of ZnPc, the YPc$_2$ line is clearly visible, whereas with 3~ML of ZnPc or less the spectra remain indistinguishable from the background, as for YPc$_2$ deposited directly on Cu(111) (Figure~\ref{fig1}e). The peak-to-peak intensities of all ten heterostructures in Figure~\ref{fig2}b confirm this behavior across resonators: for 5--10~ML of ZnPc, the intensity scatter is about 5\% on four different resonators (well within the error bars), while for thinner layers it stays at the background level of each resonator, with small variations due to the different densities of paramagnetic impurities in the substrates.

The YPc$_2$ spins are therefore either preserved or quenched, with the transition occurring between 3 and 5~ML of ZnPc. This threshold is higher than suggested by STM measurements, which indicate a decoupled electronic configuration with a preserved radical already on 2--3~ML of ZnPc~\cite{Oh2025}. The quenching observed by ESR on 2 and 3~ML of ZnPc thus points to a different process, which might act differently on the isolated molecules addressed by STM and in the multilayer films probed by ESR.

Since the quenching seems to involve the multilayer film rather than isolated molecules, a key question is the role of the film structure and of the inter-molecular interaction. In the YPc$_2$ crystal, the $\pi$ orbitals of adjacent molecules overlap weakly, and each unpaired electron remains localized on its molecule~\cite{Branzoli2011}. In our layer-by-layer films, instead, the flat-lying molecules stack face to face, and the resulting $\pi$--$\pi$ overlap may lead to a different electronic configuration. To rule out that this is the consequence of of molecular stacking, we consider the opposite extreme, a disordered film. Figure~\ref{fig2}c shows the spectra before and after the deposition of 4~ML of YPc$_2$ directly onto a resonator with a polycrystalline Cu strip, representative of device electrodes, on which the film is expected to grow disordered. This resonator, grown on r-plane sapphire, Al$_2$O$_3$(1$\bar{1}$02), contains more paramagnetic defects than those on c-plane sapphire and gives a larger background line, but the spectrum remains unchanged upon YPc$_2$ deposition. Disordered films on polycrystalline Cu are thus quenched as well, in contrast to what is observed on disordered YPc$_2$ films grown on an oxidized Cu resonator~\cite{Cho2024}. The quenching is therefore not tied to the molecular film structure but to the contact with clean Cu, from which both a sufficiently thick ZnPc film and an oxide layer protect the spins. This points to a quenching mechanism that originates at the clean metal but acts throughout the multilayer film.

\subsection{Simulations of the Quenching Mechanism}

\subsubsection{Spin Quenching by Intercalated Cu}

Previous ab initio simulations of YPc$_2$ films on Cu(111) show that the magnetization of the molecules in contact with the metal is quenched~\cite{Oh2025}, in line with the pairing of the ligand radical of TbPc$_2$ on Ag(111)~\cite{Barhoumi2019}. Extending these simulations to thicker films, we find that although the magnetization remains quenched in the substrate-adjacent layers, it is progressively recovered in the outermost layers, whose magnetic moments approach those of the free-standing molecule (Figure~S3, Supporting Information)~\cite{Oh2025}. However, this recovery is in stark contrast with the complete loss of the ESR signal observed experimentally. This discrepancy suggests an additional mechanism responsible for the spin quenching.

\begin{figure}[ht]
    \centering\includegraphics[width=1.0\linewidth]{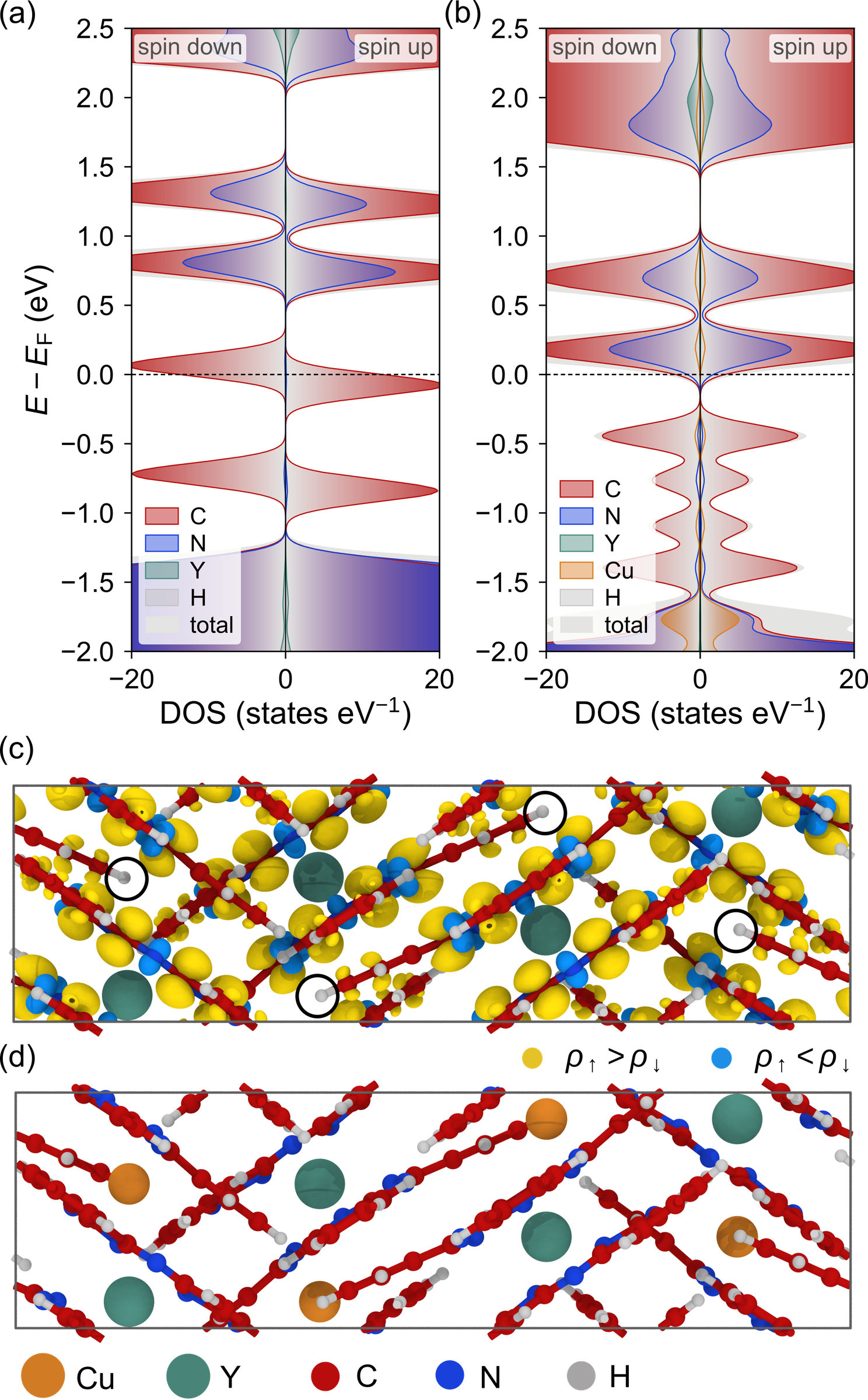}
    \caption{\textbf{Magnetic properties of Cu-doped YPc$_2$ crystal.} (a,b) Spin-resolved projected density of states of the YPc$_2$ crystal without (a) and with (b) intercalated Cu atoms (one per molecule, $x=1$). Spin-down states are plotted to the left, spin-up to the right, and the dashed line marks $E_\mathrm{F}$. With Cu, charge transfer quenches the magnetization, making the spin-up and spin-down channels mirror-symmetric. (c,d) Corresponding structures and spin density of the pristine YPc$_2$ crystal (c) and with intercalated Cu (d). The spin-density isosurfaces (iso$=6.7\times10^{-3}[e/$\AA$^3]$) are plotted in yellow ($\rho_\uparrow > \rho_\downarrow$) and blue ($\rho_\uparrow < \rho_\downarrow$); no spin density remains in (d). Black circles in (c) mark the sites occupied by Cu in (d).}
    \label{fig3}
\end{figure}

Intercalated Cu provides such a mechanism. In the YPc$_2$ crystal, each molecule keeps one unpaired electron delocalized over the Pc ligands~\cite{Boudalis2021}, as shown by the density of states (DOS) and the spin density in Figure~\ref{fig3}a,c. Introducing Cu atoms into the interlayer space quenches the magnetization (Figure~\ref{fig3}b,d). This results from the transfer of the Cu 4s$^1$ electron to the Pc ligand, which pairs the radical spin. The same mechanism removes the spin of individual YPc$_2$ molecules on Au(111) when a Cs atom is placed on them~\cite{Robles2012}. The quenching is stoichiometric: the total magnetization of YPc$_2$Cu$_x$ (four molecules per unit cell) decreases linearly from $3$ to $2$ and $1~\mu_\mathrm{B}$ as $x$ increases from $0.25$ to $0.50$ and $0.75$, and vanishes at the equimolar composition $x=1$ (Figure~S4, Supporting Information). Intercalated Ag and Au atoms quench the magnetization in the same way (Figure~S5, Supporting Information), indicating that the mechanism is not specific to Cu. In our heterostructures, the metal electrode itself provides a natural reservoir of such atoms.

\subsubsection{Climb of Cu Adatoms into the YPc$_2$ Stack}

To understand why Cu atoms from the substrate can reach the interlayer gaps of the YPc$_2$ film, we computed nudged-elastic-band (NEB) paths~\cite{Jonsson1998,CINEB} with a MLFF~\cite{MACE,MACEMP} (see Computational Details). We mapped the upward diffusion of a Cu adatom from the Cu(111) surface into the YPc$_2$ interlayers (schematic in Figure~\ref{fig4}a). Such adatoms, which detach thermally from step edges and form a two-dimensional gas on the terraces, are a known source of metal atoms for molecules adsorbed on Cu surfaces, where they drive coordination and self-metalation reactions~\cite{Barth2007,Ditze2012}. The barriers along the climb range from $1.3$ to $2.4$~eV (see Computational Details for a comparison with DFT calculations of the initial and final configurations). The lowest barriers occur for pathways that end at the molecular periphery or beyond the molecular footprint, i.e., at the hollow sites between neighboring molecules (Figures~S6--S8, Supporting Information), whereas the highest barriers are associated with pathways that end in the interlayer region directly above the Y atom. Cu atoms therefore preferentially settle between neighboring molecules rather than at the center of the stack. In all cases, however, almost the entire cost is paid at the beginning of the path, when the adatom detaches from the Cu(111) surface (Figure~S9, Supporting Information). The interface between the metal and the first molecular layer is therefore the critical region of the heterostructure.

\subsubsection{ZnPc as a Kinetic Barrier to Cu Diffusion}

\begin{figure*}[ht]
    \centering\includegraphics[width=0.9\linewidth]{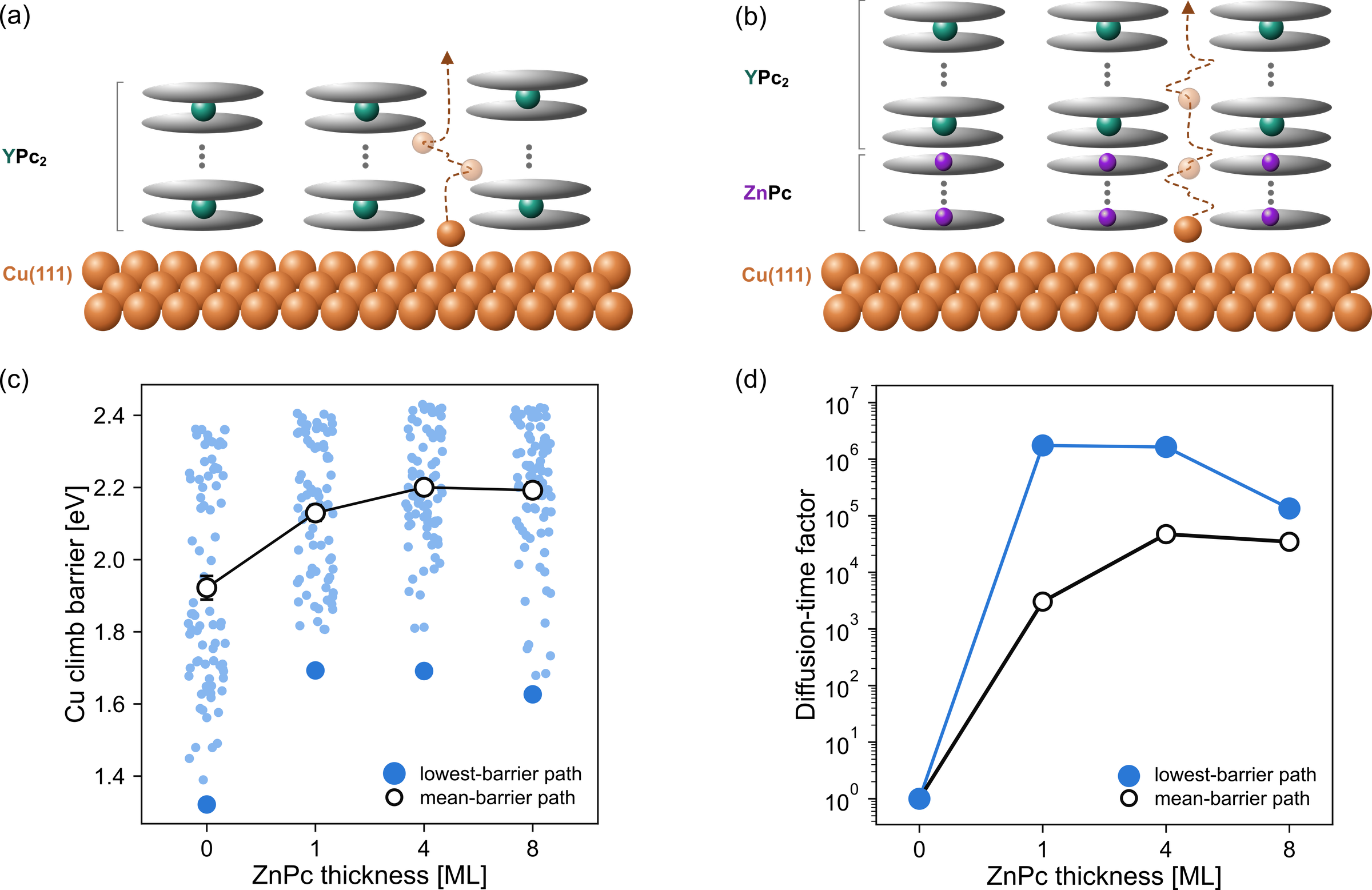}
    \caption{\textbf{Diffusion of Cu on YPc$_2$/Cu and YPc$_2$/ZnPc/Cu stacks.} (a,b) Schematic of a Cu adatom climbing from the Cu(111) surface into a YPc$_2$ stack, without (a) and with (b) a ZnPc layer. All simulations use 4~ML of YPc$_2$. (c) Barriers for the Cu climb along 82 pathways at each ZnPc thickness (0, 1, 4 and 8~ML). Small dots show the individual pathways, open circles the mean barrier, and filled circles the lowest barrier. The vertical error bars give the standard error of the mean, $\sigma/\sqrt{N}$, over the $N=82$ pathways. Note that the horizontal dispersion of the data points for each ZnPc thickness is introduced for visualization purposes, to distinguish the sampled diffusion pathways. (d) Diffusion-time factor, $\tau(m)/\tau(0)$ from Equation~(\ref{eq.rate}), at 300~K for the lowest barrier (filled circles) and the mean barrier (open circles).}
    \label{fig4}
\end{figure*}

To test whether a more compact molecular layer can hinder the diffusion at this interface, we separated the YPc$_2$ layers from the Cu(111) surface with 1, 4 and 8~ML of ZnPc, whose planar molecules form flat, ordered layers (schematic in Figure~\ref{fig4}b), and computed the same climbing paths. The resulting barriers are shown in Figure~\ref{fig4}c. Both the lowest and the mean barrier rise with the ZnPc thickness up to 4~ML and then saturate: already at 1~ML the lowest barrier rises by $\sim0.37$~eV, and it changes by less than 0.07~eV between 4 and 8~ML.

To translate these barriers into kinetics, we treat each climb as a thermally activated event within transition-state theory~\cite{Eyring1935,Vineyard1957,Hanggi1990}, with rate $R = \nu_0 \exp(-E_\mathrm{a}/k_\mathrm{B}T)$ and mean waiting time $\tau = 1/R$. Assuming the same attempt frequency $\nu_0$ for all stacks, the diffusion-time factor (${\tau(m)}/{\tau(0)}$) is independent of $\nu_0$:
\begin{equation}
    \frac{\tau(m)}{\tau(0)} = \frac{R(0)}{R(m)} = \exp\!\left[\frac{E_\mathrm{a}(m) - E_\mathrm{a}(0)}{k_\mathrm{B}T}\right],\label{eq.rate}
\end{equation}
where $m$ is the number of ZnPc monolayers, $E_\mathrm{a}(m)$ the corresponding barrier, and $k_\mathrm{B}T = 25.9$~meV at 300~K. At room temperature, the higher barrier provided by the ZnPc layer slows the Cu diffusion by a factor of up to $\sim10^6$ along the lowest-barrier pathway and $\sim10^4$ along the mean-barrier pathway (Figure~\ref{fig4}d). A ZnPc layer therefore presents a substantial kinetic barrier to Cu intercalation into the YPc$_2$ stack.

The computed increase in the diffusion-time factor is consistent with the preservation of the YPc$_2$ spins on 5~ML of ZnPc or more. Taking a few minutes as an upper limit for the quenching time of films grown on bare Cu(111), the persistence of the YPc$_2$ signal on these films throughout the 12~h measurement period implies a reduction in the diffusion rate by approximately two orders of magnitude consistent with the computed increases in the diffusion-time factor. This pronounced rise predicted for all ZnPc thicknesses, however, does not explain why the YPc$_2$ spins are preserved only when the ZnPc layer is at least 5~ML thick in the experiment. Moreover, the absolute barriers are higher than the experiment implies: with $\nu_0 = 10^{12}$--$10^{13}$~s$^{-1}$, a quenching within minutes requires an effective barrier below about 0.9~eV, whereas the lowest barrier computed on bare Cu(111) is 1.3~eV.

\begin{figure*}[ht]
    \hspace*{-0.02\textwidth}
	\centerline{\includegraphics[width=0.75\textwidth]{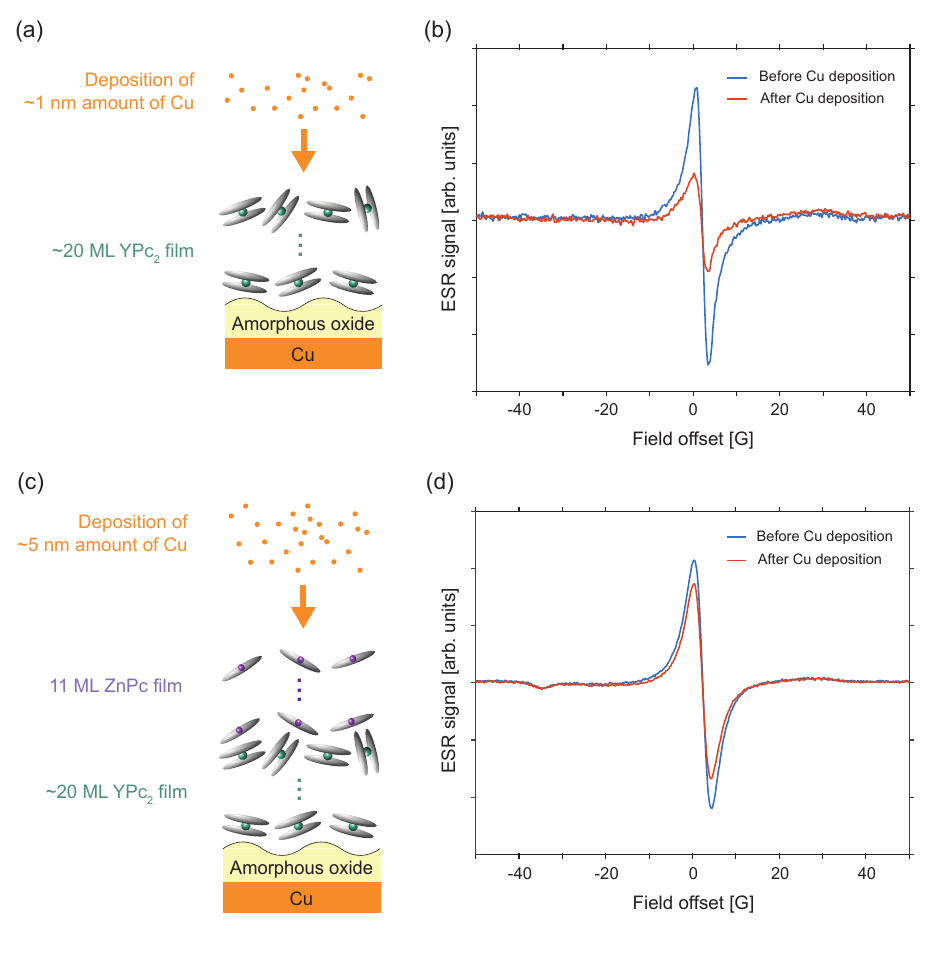}}
    \caption{\textbf{Effect of Cu deposited on top of bare and ZnPc-capped YPc$_2$ films.} (a) Schematic and (b) CW ESR spectra before (blue) and after (red) the deposition of \textasciitilde1~nm (nominal thickness) of Cu onto \textasciitilde20~ML of YPc$_2$ grown on the amorphous oxide of an air-exposed Cu resonator. (c) Schematic and (d) CW ESR spectra before (blue) and after (red) the deposition of \textasciitilde5~nm of Cu onto \textasciitilde20~ML of YPc$_2$ capped by 11~ML of ZnPc. The field is given as offset from the YPc$_2$ resonance; the weak lines at $+33$~G (b) and $-36$~G (d) arise from paramagnetic defects in the sapphire. All spectra were recorded at 300~K in X-band, with a sweep rate of 1~G/s and 400 averages. \label{fig5}}
\end{figure*}

Two factors can account for these differences. First, the simulations describe an ideal column of flat-lying molecules on a flat Cu(111) terrace. Real films contain disorder, domain boundaries and dislocations, which can provide more favorable diffusion paths, as observed for metal atoms penetrating molecular films along grain boundaries and packing defects~\cite{Kampen2004,Zhitenev2006}. Such paths may also explain why thin ZnPc layers are less effective than predicted. Second, the barriers are computed with the MACE-OMAT-0 MLFF, whose training dataset consists of bulk inorganic crystals and does not include surface or molecular systems~\cite{OMat24}. While the initial state of the Cu climb lies within the regime where the model is most accurate~\cite{Mehdizadeh2025}, the saddle point and final state involve direct interactions between Cu and the Pc ligands, which are poorly represented in the training data. The MACE-OMAT-0 tends to stiffen the potential energy surface of molecular systems~\cite{Kim2026}, potentially overestimating the corresponding diffusion barriers. This limitation is consistent with reported errors of $\sim0.5$~eV for molecule--metal interactions~\cite{Batatia2025MH1} and with our DFT benchmark (see Computational Details). Nevertheless, since comparable configurations are sampled for stacks with and without ZnPc, these deviations are expected to affect both systems similarly. Thus, the computed relative barrier increase upon ZnPc insertion is more reliable than the absolute barrier values.

\subsection{Metal Deposited on Top of the Film}

The simulations identify intercalated Cu as the origin of the quenching. We test this conclusion directly by introducing Cu into the film from the opposite side, depositing it on top of YPc$_2$ films (Figure~\ref{fig5}). This configuration also reproduces the deposition of a top electrode in a vertical device, where metal atoms evaporated onto the molecular film can penetrate into it~\cite{Hirose1996,Durr2003,Xiong2004}. To separate the effect of the top deposition from that of the electrode underneath, the films are grown on a resonator whose Cu strip surface has been oxidized by exposure to air before reinsertion into the vacuum chamber. YPc$_2$ films grown on this oxide preserve their spins despite their disordered structure~\cite{Cho2024}, and a \textasciitilde20~ML film shows a strong ESR line.

Figure~\ref{fig5}b shows the CW ESR spectra before and after the deposition of about 1~nm (nominal thickness) of Cu onto the bare YPc$_2$ film. The YPc$_2$ line drops to 35\% of its initial intensity. The line of paramagnetic defects in the sapphire at $+33$~G remains unchanged, showing that the sensitivity of the resonator is not affected by the deposited metal. The loss of signal therefore reflects spins quenched in the film. Assuming that each YPc$_2$ layer contributes equally to the signal, as in Figure~\ref{fig1}f, this loss corresponds to the equivalent of about thirteen of the \textasciitilde20 layers, far more than the topmost molecules in direct contact with the deposited Cu, indicating that Cu penetrates deep into the film.

Figure~\ref{fig5}c,d shows the same experiment on a \textasciitilde20~ML YPc$_2$ film capped by 11~ML of ZnPc, well above the threshold found in Figure~\ref{fig2}. Although the amount of deposited Cu is about five times larger, the YPc$_2$ line decreases only to 78\% of its initial intensity, while the defect line at $-36$~G remains unchanged. The ZnPc cap therefore also preserves the spins when metal is deposited on top. The residual loss of 22\% likely reflects the structure of the cap. Grown on the disordered YPc$_2$ film, the ZnPc layer is less compact than on Cu(111), so that Cu atoms can diffuse more easily through its less dense regions and quench a small fraction of the YPc$_2$ film. In addition, \textasciitilde1~nm (nominal thickness) of Ag deposited on top of \textasciitilde30~ML YPc$_2$ film reduces the signal by 44\% (Figure~S2, Supporting Information), showing that the effect is not specific to Cu, in line with the simulations of intercalated Ag (Figure~S5, Supporting Information).

\section{Conclusion}

In summary, we have shown that a clean metal electrode can quench the spins of a molecular film far beyond the molecule--metal interface. By probing YPc$_2$ heterostructures in situ on a Cu(111) resonator, we find that films as thick as 15~ML grown directly on the metal show no detectable spin signal, as do disordered films on polycrystalline Cu, whereas five or more monolayers of ZnPc preserve the spins of all YPc$_2$ layers. Our simulations trace the quenching to Cu atoms that diffuse into the film and pair the radical spins by charge transfer, and show that ZnPc raises the barrier for this diffusion. Metal deposited on top of the film, as in the fabrication of a top electrode, also quenches the spins, whereas a ZnPc cap largely allows preserving them.

These results identify metal diffusion as a factor that acts far from the interface and, alongside the electronic coupling, governs the spin properties of molecular heterostructures. Since the effect is not limited to Cu, it should be considered for metal electrodes in general, both when the molecules are grown on the electrode and when the electrode is deposited on top of them. Interface layers in vertical devices should therefore be designed not only to decouple the spins electronically, but also to act as barriers against metal diffusion. Quantifying this diffusion in real films, where disorder, domain boundaries and dislocations can provide preferential pathways, remains an open challenge. The in situ approach used here, in which the electrode itself forms the ESR resonator, gives access to buried interfaces layer by layer and at room temperature, and can be extended to other combinations of metals, molecules and interface materials. This will help establish design principles for interfaces that preserve molecular spins, a key step towards their integration into spintronic and quantum devices.

\section{Experimental Section}

 \textit{Resonator Fabrication}: The Cu(111) strips (\textasciitilde3~$\mu$m thick) were grown epitaxially on c-plane sapphire (MTI Corp.) by using a commercial effusion cell evaporator (ACME Technology, RHE35) at 1250~$^\circ$C in a separate metal deposition chamber with a base pressure of 1$\cdot$10$^{-8}$~mbar~\cite{Nguyen2026Resonator}. To obtain single crystalline Cu(111), the sapphire was heated to 200~$^\circ$C with a resistive substrate stage heater prior to the start of the deposition. Typical deposition time for the growth of 3~$\mu$m thick Cu strip was 2~h. The polycrystalline Cu strip on r-plane sapphire (MTI Corp.) was grown using the same thermal evaporator in the same metal deposition chamber, but without any substrate stage heating. The deposition rate was calibrated by a thickness monitor based on quartz microbalance.

\textit{Surface Preparation}: After the single crystal resonator fabrication, the Cu(111) surface was cleaned in the UHV chamber by Ar$^+$ sputtering (1$\cdot$10$^{-5}$~mbar, 0.8~kV). For the selected resonators which were reused (Figure~\ref{fig2}a and b), the previously sublimated molecular film was removed by annealing at 400~$^\circ$C in UHV followed by Ar$^+$ sputtering (1$\cdot$10$^{-5}$~mbar, 0.8~kV). The oxidized resonators (Figure~\ref{fig5} and S2) were obtained by exposing the resonators to air for more than a day after fabrication.

\textit{Molecule Synthesis and Sublimation}: YPc$_2$ powder was synthesized in-house following a solvothermal route with minor modifications~\cite{Oh2025}. ZnPc was purchased from Sigma-Aldrich (97\% purity). The molecules were sublimated from a commercial multi-cell evaporator (Kentax GmbH, TCE-BSC) at 370~$^\circ$C (YPc$_2$) and 350~$^\circ$C (ZnPc) onto the substrates held at room temperature, after purifying by sublimation under UHV at 360~$^\circ$C (YPc$_2$) and 340~$^\circ$C (ZnPc) for extended periods. The deposition rate was calibrated by AES on a bulk Cu(111) single crystal (SPL), using the C/Cu Auger ratio calibrated against the coverage measured by STM (Figure~S1, Supporting Information).

\textit{Metal Deposition}: Cu and Ag were evaporated from commercial effusion cell evaporators (ACME Technology, RHE35, and FUTEC, K-Cell-1) at 1250 and 950~$^\circ$C, respectively, in the metal deposition chamber described above (base pressure of 1$\cdot$10$^{-8}$~mbar). The deposition rates were calibrated by a thickness monitor based on quartz microbalance.

\textit{ESR Measurements}: All CW ESR spectra were recorded with a home-built spectrometer specializing in measurements of thin and low dimensional spin ensembles~\cite{Cho2024} at 300~K and at the fundamental resonance frequency of the resonators (about 9.7~GHz, varying slightly between resonators). Microwave power of 0.1~mW (incident to resonators) and field modulation of 4~G at 100~kHz were used.

\textit{STM Measurements}: The STM image in Figure~\ref{fig1}b was acquired with a commercial STM (RHK Technology, PanScan Freedom) with $V=2.1$~V and $I=30$~pA, at 10~K and 4$\cdot$10$^{-10}$~mbar. The STM images in Figure~S1 were acquired with a home-built STM with $V=2$~V and $I=50$~pA, at 120~K and 5$\cdot$10$^{-10}$~mbar. The images were taken in a constant current mode with scan speed of 1--2~nm~s$^{-1}$, and filtered using WSxM software~\cite{Horcas2007}.

\label{methods}\textit{Computational Details}: Spin-polarized density functional theory (DFT) calculations were performed with the plane-wave code Quantum ESPRESSO (v7.5)~\cite{QE2009,QE2017}. They used the Perdew--Burke--Ernzerhof (PBE) generalized-gradient functional~\cite{PBE} with Grimme's D3 dispersion correction~\cite{D3} and projector-augmented-wave (PAW) potentials~\cite{Blochl,KresseJoubert}. We used a kinetic-energy cutoff of 80~Ry, and the charge-density cutoff was 480~Ry. Self consistency was converged to $10^{-7}$~Ry. Geometries were optimized with the Broyden--Fletcher--Goldfarb--Shanno (BFGS) algorithm until the total-energy change between steps was
below $10^{-4}$~Ry and the residual forces were below $10^{-3}$~Ry\,bohr$^{-1}$.

The molecular and Cu-intercalated crystals were built from the X-ray structure of the dichloromethane solvate YPc$_2$CH$_2$Cl$_2$ (space group $Pnma$, $a=28.12$, $b=22.95$, $c=7.94$~\AA)~\cite{ypc2struct}. The CH$_2$Cl$_2$ molecules were removed, leaving four YPc$_2$ molecules per orthorhombic cell. Brillouin zone was sampled with a $1\times1\times3$ Monkhorst--Pack mesh~\cite{MP}. The YPc$_2$ films on Cu(111) were modeled in a hexagonal cell of $17.47\times19.96$~\AA$^2$. The 2~ML, 3~ML, and 4~ML were built by stacking molecules vertically with an Y--Y separation of 8.48~\AA. 15.6~\AA~of vacuum was included in the supercell.

The Cu-climb simulations used the MACE-OMAT-0 MLFF model~\cite{MACE,MACEMP}, an equivariant potential trained on the PBE/PBE+$U$ OMat24 dataset~\cite{OMat24}, with the inclusion of the D3 dispersion correction with Becke--Johnson damping~\cite{D3BJ}. The substrate was a four-layer Cu(111) slab in an $8\times8$ hexagonal cell (20.18~\AA) with the bottom two layers fixed. It carries a column of different thicknesses flat-lying YPc$_2$ molecules, each rotated by
$45^\circ$ about the column axis with respect to the one below. In the buffered models, $m=1$, 4 or 8 flat ZnPc layers were inserted between the Cu surface and the
YPc$_2$. All structures were relaxed with the FIRE algorithm~\cite{FIRE} until the residual forces were below 0.05~eV\,\AA$^{-1}$. For the force fields NEB diffusion of the Cu, we sampled an ensemble of 82 paths, for each of the four systems. A Cu adatom is placed 2.1~\AA~above the top Cu layer in the void between
YPc$_2$ columns. All configurations differ in the target inter-YPc$_2$-layer gap (gaps~1--3, see Figures~S7 and S8, Supporting Information, counted from the substrate) and in the lateral distance $r$ of the final site from the molecular axis ($3.5 \le r \le 11$~\AA, spanning the interior of the Pc footprint and the hollow region between neighboring molecules).

To assess the accuracy of the MLFF, we performed additional DFT calculations for the initial and final configurations of Cu diffusion in the YPc$_2$ crystal and on 4L-YPc$_2$/Cu(111). For both, the energy difference between DFT and MLFF calculations was approximately $0.5$~eV. This difference is consistent with reported mean errors of $\sim0.5$~eV for MACE-OMAT-0 calculations of molecules adsorbed on metal surfaces, including dispersion corrections~\cite{Batatia2025MH1}. More generally, MLFFs deviate from DFT barriers by a few tenths of an eV on average, with larger deviations possible for high barriers such as those considered here~\cite{Bheemaguli2026}.

MACE-OMAT-0 softens the potential energy surface of bulk materials considerably less than earlier universal force fields, which tend to underestimate diffusion barriers~\cite{Mehdizadeh2025,Deng2025}. In contrast, it stiffens the potential energy surface of molecular systems~\cite{Kim2026}, potentially overestimating the energy required for an adatom to move in the vicinity of molecules, for instance by locally lifting the Pc arms~\cite{Smykalla2015} or moving between two YPc$_2$ layers. For comparison, DFT calculations including dispersion corrections yield 0.91~eV for a Cu adatom diffusing from Ag(111), beneath H$_2$Pc, to its molecular center~\cite{Bao2018}, comparable to the upper bound implied by our experiment.

\textit{Statistical Analysis}: The vertical error bars along the y-axis of Figure~\ref{fig1}f and \ref{fig2}b represent the 95\% confidence bounds of the amplitude (A) from fitting the experimentally observed ESR lines to the first derivative of a Lorentzian lineshape function, $\frac{A\cdot16\Gamma(x-x_0)}{\pi[(\Gamma/2)^2+4(x-x_0)^2]^2}$, with a fixed x-offset ($x_0=0$) and width ($\Gamma=5$~G). The fits were performed with MATLAB (MathWorks). The horizontal error bars along the x-axis of Figure~\ref{fig1}f and \ref{fig2}b represent the additive errors in determining YPc$_2$ and ZnPc thickness, based on the previously mentioned molecule sublimation rate calibration by C/Cu AES signals. The error bars in Figure~\ref{fig4}c are the standard error of the mean barrier, $\sigma/\sqrt{N}$, where $\sigma$ is the standard deviation of the barriers of the $N = 82$ Cu climb pathways at each ZnPc thickness. STM images were analyzed and visualized with WSxM~\cite{Horcas2007}. The analysis of the STM images was assisted by Claude (Anthropic).

\begin{acknowledgments}
This work was supported by the Institute for Basic Science (IBS-R027-D1). During the preparation of this work, the authors used Claude (Anthropic) to assist with the analysis of the STM images and with editing the text. The authors reviewed and edited all content and take full responsibility for the publication.
\end{acknowledgments}

\section*{Conflicts of Interest}
The authors declare no conflicts of interest.

\section*{Data Availability Statement}
Data of this work are available from the corresponding authors upon reasonable request.

\bibliography{references}

\clearpage
\onecolumngrid
\begin{center}
{\large\textbf{Supporting Information}}\\[6pt]
{\large Suppressing Long-Range Metal-Induced Spin Quenching in Molecular Spin Heterostructures}
\end{center}
\vspace{12pt}

\setcounter{section}{0}
\setcounter{figure}{0}
\setcounter{table}{0}
\setcounter{equation}{0}
\renewcommand{\thesection}{S\arabic{section}}
\renewcommand{\thefigure}{S\arabic{figure}}
\renewcommand{\thetable}{S\arabic{table}}
\renewcommand{\theequation}{S\arabic{equation}}

\section{Calibration of sublimation rate}

\begin{figure*}[p]
\centering
\includegraphics[width=\textwidth]{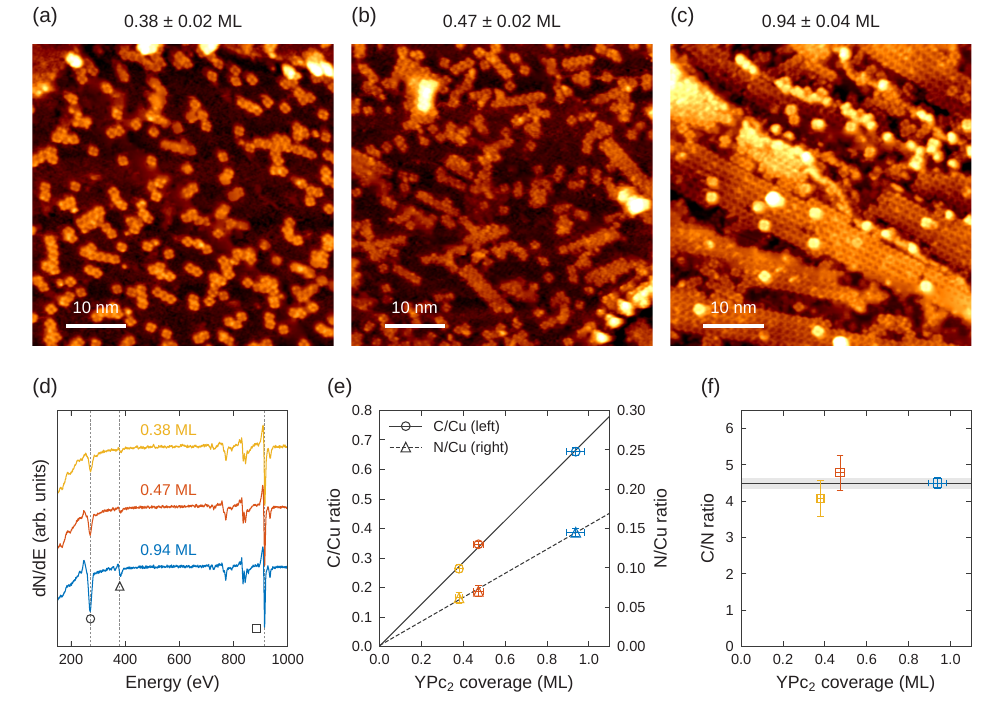}
\caption{Calibration of the molecular coverage on Cu(111). (a--c) STM images of YPc$_2$ on a Cu(111) single crystal at $0.38 \pm 0.02$, $0.47 \pm 0.02$ and $0.94 \pm 0.04$~ML ($50 \times 50$~nm$^2$, 120~K; bias and current set-point 2~V and 50~pA for all images). (d) AES spectra of the same samples (primary beam energy 3~keV), normalized to the peak-to-peak amplitude of the Cu LMM transition and offset for clarity; the circle, triangle and square mark the C KLL, N KLL and Cu LMM transitions. (e) Peak-to-peak C/Cu (circles, left axis) and N/Cu (triangles, right axis) ratios as a function of the YPc$_2$ coverage, with linear fits. (f) C/N peak-to-peak ratio as a function of the YPc$_2$ coverage; the line and the shaded band show the weighted mean and its standard error. In (e) and (f), the colors follow the spectra in (d); horizontal error bars are the standard errors of the coverage over 15, 5 and 4 STM images, respectively, and vertical error bars are derived from the baseline noise of the AES spectra.}
\label{figS1}
\end{figure*}

The Continuous-wave (CW) electron spin resonance (ESR) intensities in Figure~1 and 2 of the main text are discussed as a function of the thickness of the molecular films, which allows comparing heterostructures grown on different resonators. This requires the amount of molecules delivered in each sublimation step to be well calibrated. However, as the Cu(111) strip of the resonator is electrically floating, it is difficult to perform in situ scanning tunneling microscopy (STM) and Auger electron spectroscopy (AES) measurements necessary for calibration directly on the resonator. We therefore calibrate the sublimation rate on a bulk Cu(111) single crystal, where the molecular coverage  can be measured directly with sub-monolayer accuracy and precision, and this allows us to set the thickness of the films on the resonators through the sublimation time. The calibration proceeds in two steps, carried out in two different ultra-high vacuum (UHV) setups that share AES as a common probe. In the first setup, which combines STM with AES, we relate the C and N, and Cu Auger signals of yttrium phthalocyanine double-decker (YPc$_2$) and single crystal Cu, respectively, to the coverage measured by STM (Figure~\ref{figS1}). In the second one, our home-built, surface-sensitive ensemble ESR setup, whose preparation chamber is also equipped with AES, we use this relation to calibrate the sublimation rate of the thermal evaporator employed to grow the films on the resonators. AES thus bridges the two setups and transfers the coverage scale established by STM to the ESR experiments reported in the main text.

Figure~\ref{figS1}a--c shows STM images of three YPc$_2$ preparations, obtained by sublimating the molecules onto the clean Cu(111) surface held at room temperature and imaged at 120~K. YPc$_2$ adsorbs flat and forms first-layer islands that extend with increasing coverage, while a small fraction of the molecules already adsorbs in the second layer. We define the coverage as the area of the first layer plus the area of the second-layer molecules, so that 1~monolayer (ML) corresponds to a closed layer of flat-lying molecules, as in the main text. The STM images were analyzed with WSxM~\cite{Horcas2007}, with the assistance of Claude (Anthropic). To measure the first-layer area, we threshold the topography at half the apparent height of the first-layer islands, which makes the result largely insensitive to the finite lateral resolution at the island edges. The threshold relies on a correct reference for the Cu level, which we obtain in two different ways depending on the coverage. At 0.38 and 0.47~ML, many images contain step edges and pits, where a global background would merge the substrate next to a step with the molecules. Here, we level each terrace separately before thresholding. At 0.94~ML, the bare Cu is reduced to small patches that no longer provide a reference for each terrace, and we subtract a large-scale background instead. In this case, only connected depressions within 0.05~nm of the Cu level are counted as uncovered, so that molecular areas with a lower apparent height are assigned to the first layer. Second-layer molecules are finally identified as the objects higher than the midpoint between the first-layer plateau and 0.40~nm above the Cu surface. Averaging over 15, 5 and 4 images, respectively, we obtain coverages of $0.38 \pm 0.02$, $0.47 \pm 0.02$ and $0.94 \pm 0.04$~ML, where the uncertainties are the standard errors.

On the same samples, we then acquire AES spectra with a primary beam energy of 3~keV (Figure~\ref{figS1}d). Besides the Cu LMM transition of the substrate at about 915~eV, the spectra show the C KLL and N KLL transitions of the molecules at about 272 and 380~eV, respectively, whose intensity grows with the coverage. We quantify each transition by the peak-to-peak amplitude of the derivative spectrum, with an uncertainty given by the noise of the baseline next to it. Figure~\ref{figS1}e shows the resulting C/Cu and N/Cu ratios as a function of the coverage. Both ratios increase linearly, and fits that take into account the uncertainties of both the coverage and the ratios give slopes of $0.71 \pm 0.07$~ML$^{-1}$ for C/Cu and $0.15 \pm 0.02$~ML$^{-1}$ for N/Cu, with intercepts of $0 \pm 0.04$ and $0 \pm 0.01$. The vanishing intercepts show that the clean surface carries no detectable C or N. The whole signal therefore arises from the molecules, and the ratios provide a direct measure of the amount of YPc$_2$. Consistently, the C/N ratio does not depend on the coverage and amounts to $4.5 \pm 0.1$ (Figure~\ref{figS1}f), as expected for molecules that adsorb intact. For the calibration we use the C/Cu slope, since the C transition is the most intense of the two and gives the smaller relative uncertainty.

The films on the resonators are grown in the preparation chamber of the ESR setup with a commercial Kentax evaporator. Its body has a custom length that brings the crucible within a few centimeters of the substrate, which minimizes the temperature required for sublimation and the amount of material consumed. To calibrate the sublimation rate, we deposit a sub-monolayer amount of YPc$_2$ on a Cu(111) single crystal in the same chamber, measure its C/Cu ratio by AES at 3~keV, and convert it into a coverage with the slope obtained above. Repeating this procedure periodically over several weeks shows that the deposited amount remains proportional to the deposition time. Hence, the thickness of each film is set by the deposition time at the calibrated rate. The same calibration applies to zinc phthalocyanine (ZnPc), which has the same C/N ratio as YPc$_2$ but carries half the number of C and N atoms on a comparable footprint. 1~ML ZnPc therefore gives half the C/Cu ratio of 1~ML YPc$_2$.

\section{ESR signal reduction with silver deposition}

\begin{figure*}[htbp]
\hspace*{+0.\textwidth}
\centering
\includegraphics[width=0.55\linewidth]{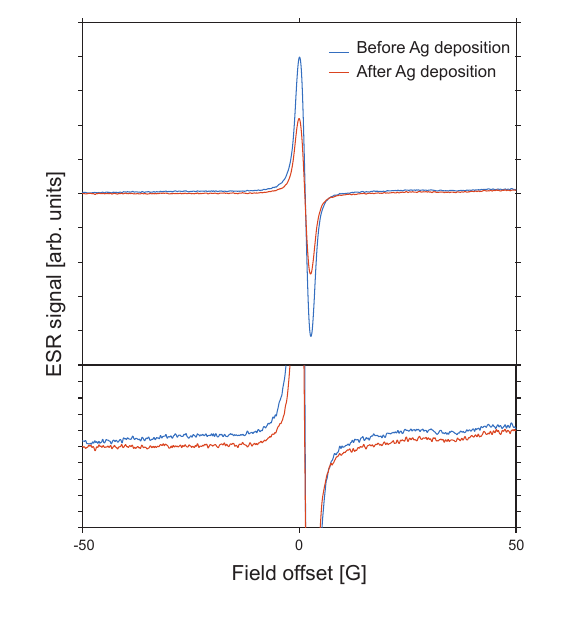}
\caption{ESR spectra of \textasciitilde30~ML YPc$_2$ film before (blue) and after (red) the deposition of 1~nm of Ag. The lower panel shows a close-up of the baseline. The spectra were recorded at 300~K in X-band, with a sweep rate of 1~G/s and 400 averages.}
\label{figS2}
\end{figure*}

To test whether the quenching by metal deposited on top of the YPc$_2$ film is specific to Cu, we deposit 1~nm (nominal thickness) of Ag onto \textasciitilde30~ML of YPc$_2$ grown on the oxidized resonator, following the same procedure as for Cu (Figure~5 of the main text). The YPc$_2$ line decreases by 44\% upon the Ag deposition (Figure~\ref{figS2}).

\newpage

\section{Magnetic properties of 3~ML and  4~ML of YPc$_2$ on Cu(111)}\label{si.magnetypc2}
\begin{figure*}[htbp]
\hspace*{+0.\textwidth}
\centering
\includegraphics[width=0.8\linewidth]{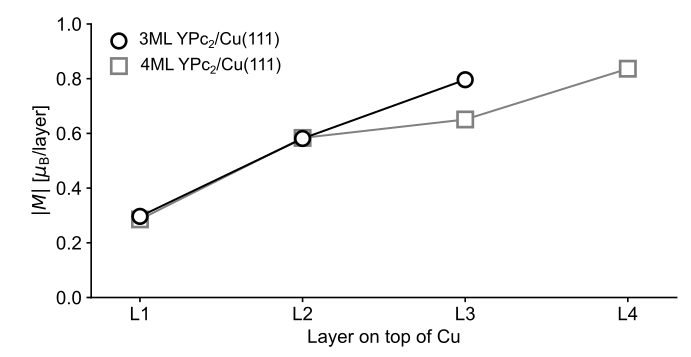}
\caption{\textbf{Spin densities of 3~ML and 4~ML of YPc$_2$ on Cu(111)} Absolute magnetic moment $|M|$ per molecular layer for 3~ML (circles) and 4~ML (squares) of YPc$_2$/Cu(111). L1 is the layer in contact with Cu. The moment is reduced in L1 ($\sim0.3~\mu_B$) and grows layer by layer, reaching $\sim0.8~\mu_B$ in the topmost layer.}
\label{figSIspindensity}
\end{figure*}

Simulations of 3~ML and 4~ML YPc$_2$ films on Cu(111) show that the molecular spin is strongly reduced near the substrate and recovers towards the surface (Figure~\ref{figSIspindensity}). The absolute layer moment $|M|$ is $\approx 0.3\,\mu_\mathrm{B}$ in the first layer (L1), in contact with Cu, rises to $\approx 0.6\,\mu_\mathrm{B}$ in L2, and reaches $0.80$ and $0.84\,\mu_\mathrm{B}$ in the outermost layer of the 3L and 4L films. Those top-layer values are close to the $1\,\mu_\mathrm{B}$ of the free $S=1/2$ YPc$_2$ radical, so the spin is largely preserved at the surface.

\vspace{10cm}

\newpage
\section{Magnetic properties of Cu-doped YPc$_2$ crystal}\label{si.magcudoped}
\begin{figure*}[htbp]
\hspace*{+0.\textwidth}
\centering
\includegraphics[width=0.8\linewidth]{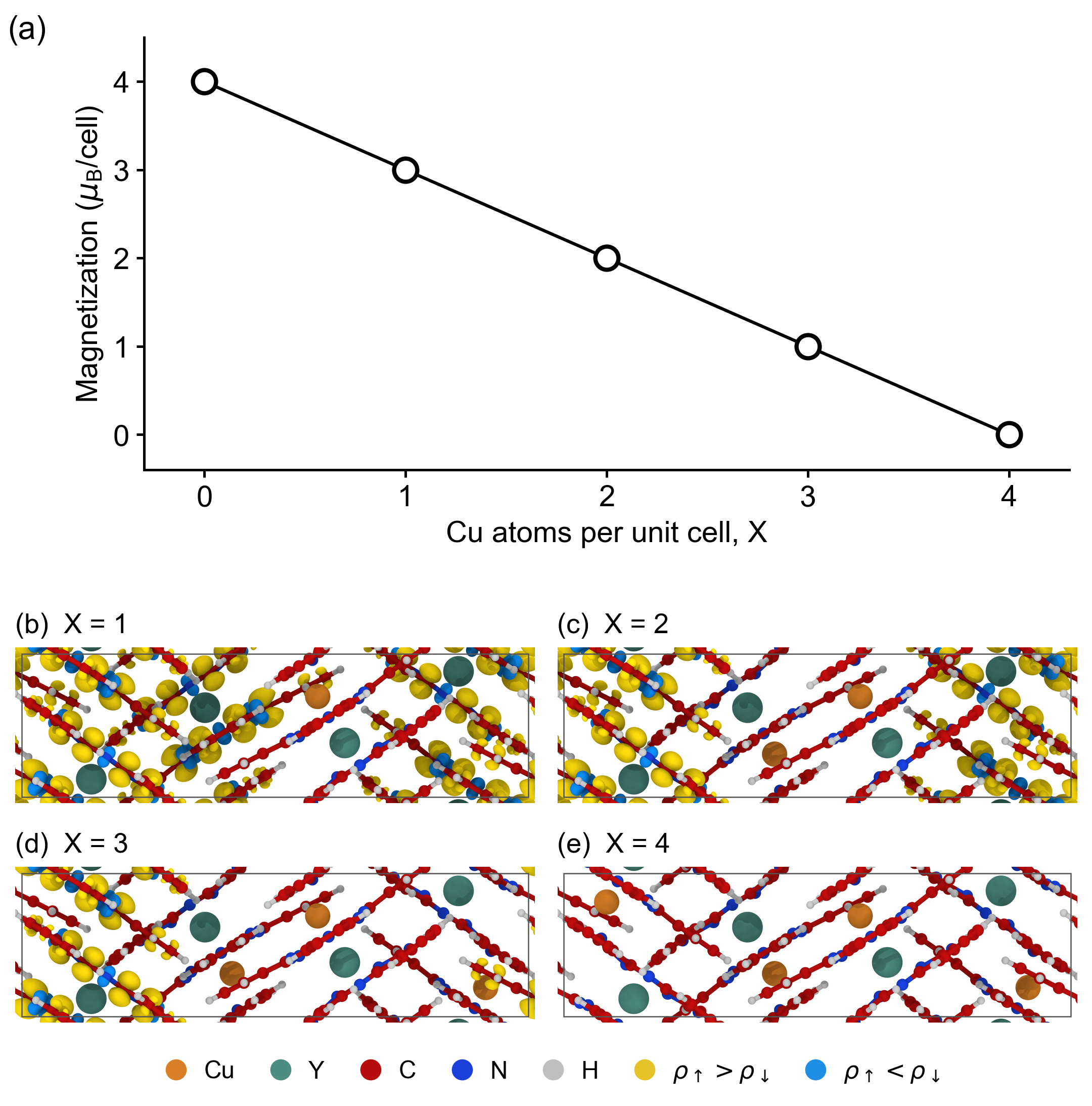}
\caption{\textbf{Magnetization of Cu-doped YPc$_2$ crystal}  (a) Total magnetization of the YPc$_2$ powder cell (4 YPc$_2$ per cell) against the number of Cu atoms per cell, $X$. It falls linearly from 4 to 0 $\mu_B$, so each Cu atom removes 1 $\mu_B$, i.e. one YPc$_2$ radical spin. (b)–(e) Spin density $\rho_\uparrow-\rho_\downarrow$ of the same cell for $X = 1,2,3$ and $4$. Yellow and blue isosurfaces (iso$=6.7\times10^{-3}$e/A$^3$) mark $\rho_\uparrow>\rho_\downarrow$ and $\rho_\uparrow<\rho_\downarrow$, respectively. The spin density sits on the Pc $\pi$-orbital and disappears from one more molecule with each added Cu, until it vanishes completely at $X=4$.}
\label{figSIpowder}
\end{figure*}

The crystalline phase of YPc$_2$ exhibits a total magnetization of 4 $\mu_B$, with each molecule in the unit cell retaining one unpaired electron delocalized over the Pc ligands. Upon introducing intercalated Cu atoms, the total magnetization decreases linearly with increasing Cu concentration, as shown in Figure~\ref{figSIpowder} for Cu$_X$(YPc$_2$).

\newpage

\section{Magnetic properties of Ag- and Au-doped YPc$_2$ crystal}\label{si.dosagau}
\begin{figure*}[htbp]
\hspace*{+0.\textwidth}
\centering
\includegraphics[width=1.0\linewidth]{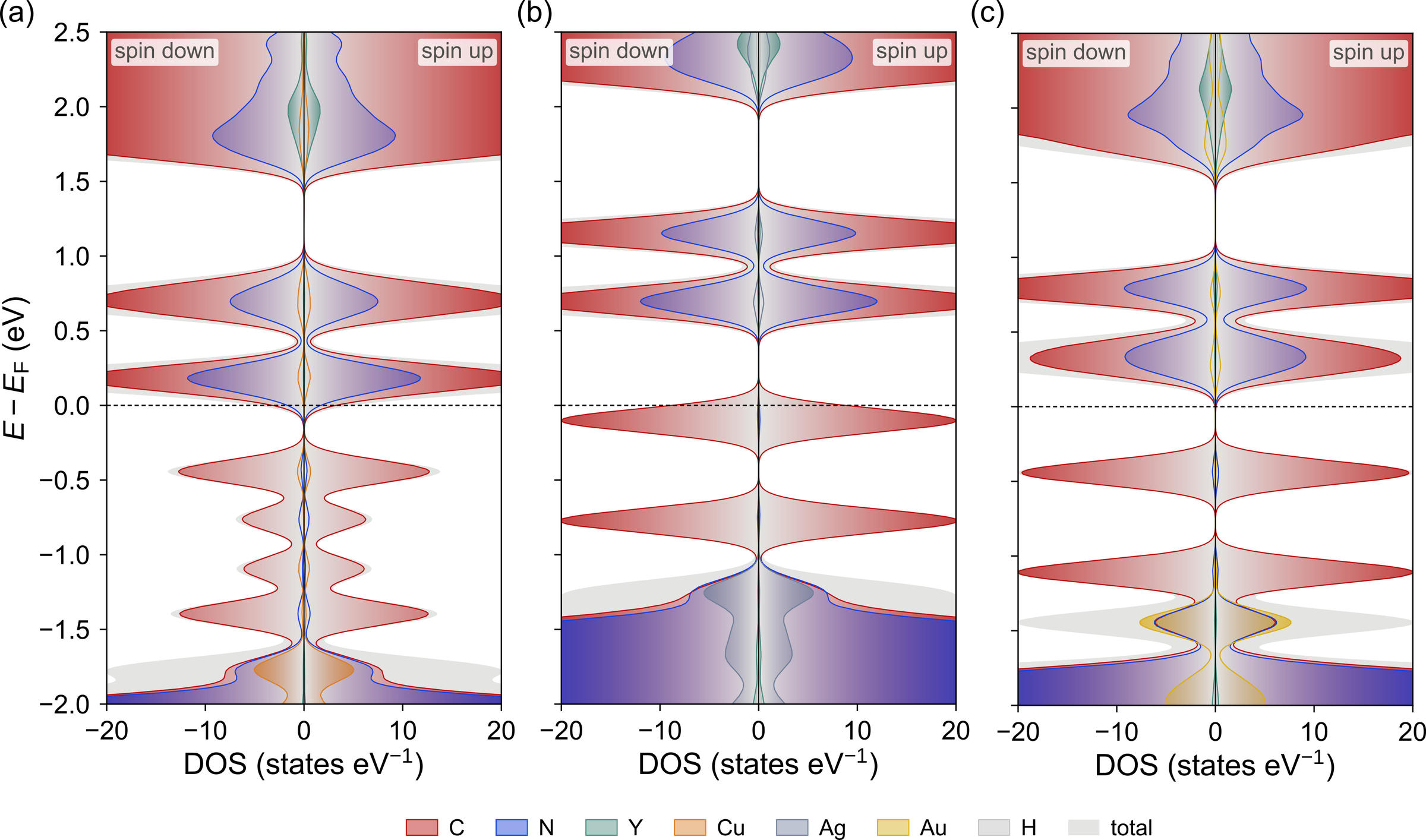}
\caption{\textbf{Density of states of Cu-, Ag- and Au-doped YPc$_2$ crystal}  (a–c) Spin-resolved DOS of the YPc$_2$ unit cell containing an equimolar concentration of YPc$_2$ and intercalated Cu (a), Ag (b) and Au (c) atoms. In all three cases, the spin-up and spin-down DOS are identical, indicating complete quenching of the magnetization upon doping.}
\label{figSIdosagau}
\end{figure*}

We introduced intercalated Ag and Au atoms into crystalline YPc$_2$, forming Ag$_4$YPc$_2$ and Au$_4$YPc$_2$. As shown in Figure~\ref{figSIdosagau}, both systems exhibit identical spin-up and spin-down density of states, similar to the Cu-doped case. This indicates that the magnetization is vanished upon doping.

\newpage

\section{Cu diffusion on YPc$_2$/ZnPc($n$L)/Cu(111), $n=0,1,4$~and~$8$}\label{si.diffusionexample}

\begin{figure*}[htbp]
\hspace*{+0.\textwidth}
\centering
\includegraphics[width=0.8\linewidth]{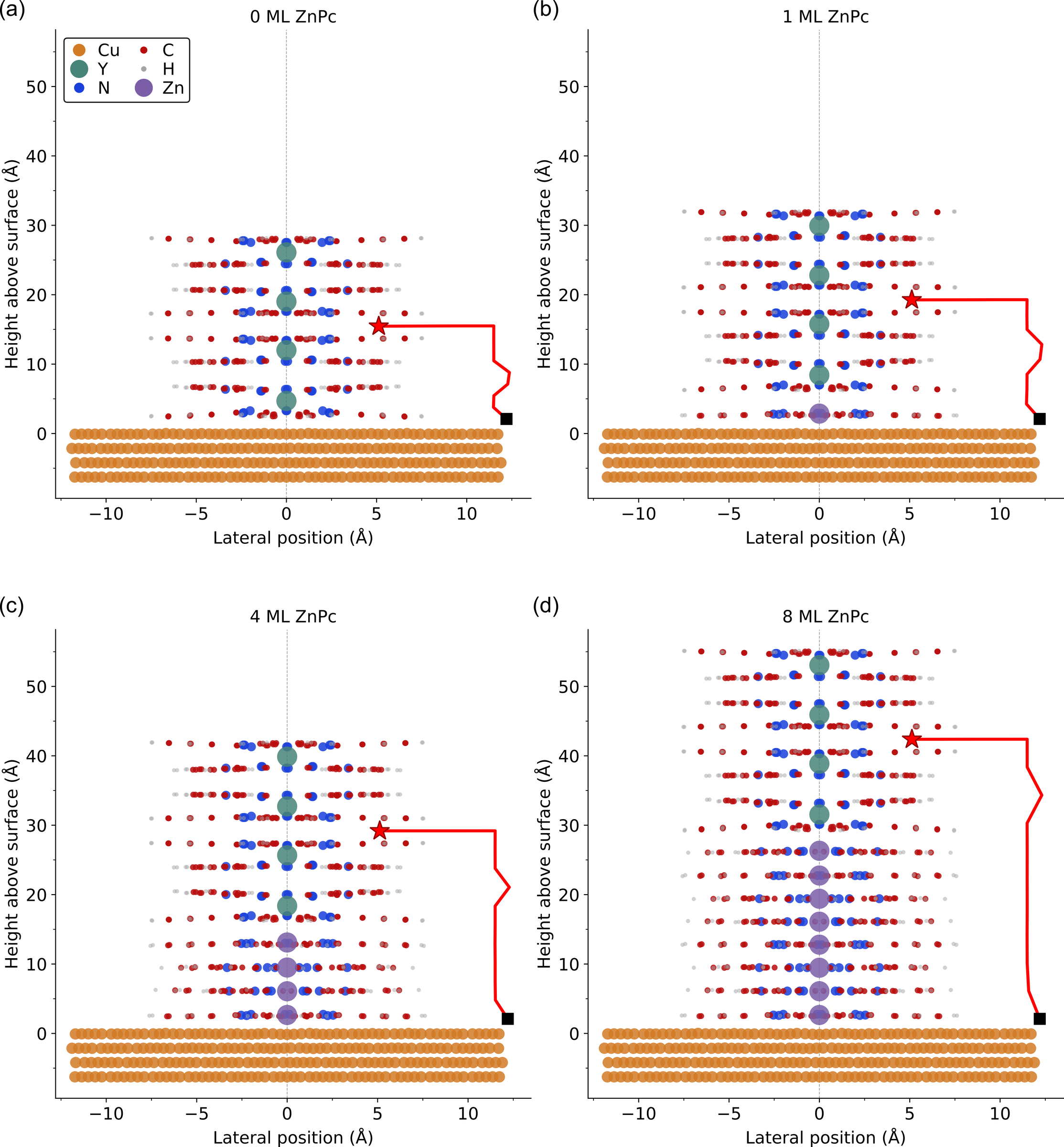}
\caption{\textbf{Climbing path in the four systems.} Side views of the relaxed structures for 0, 1, 4 and 8 ML ZnPc (a–d), seen perpendicular to the Cu path, with the same scenario in every system. The horizontal axis is the position along the path direction, measured from the column axis (vertical dashed line). The black square marks the start on Cu(111). The red line is the relaxed Cu path.  The red star marks the final site which for these cases correspond to the Cu in the gap 2. In this case, the barriers are 2.17, 2.29, 2.36 and 2.30 eV for 0, 1, 4 and 8 ML ZnPc, respectively.}
\label{figS3}
\end{figure*}

To simulate how Cu climbs with different amounts of ZnPc, we use a column of four stacked YPc$_2$ molecules on top of $n$ layers of ZnPc. The Cu adatom starts on Cu(111) at 11.5~\AA\ from the column axis and ends in one of the gaps between stacked YPc$_2$ molecules, at a distance of 3.5--11~\AA\ from the molecular axis. Figure~\ref{figS3}(a--d) shows a schematic of one of the climbing paths for YPc$_2$/ZnPc($n$L)/Cu(111) for $n=0,1,4$~and~$8$.

\begin{figure*}[htbp]
\hspace*{+0.\textwidth}
\centering
\includegraphics[width=0.9\linewidth]{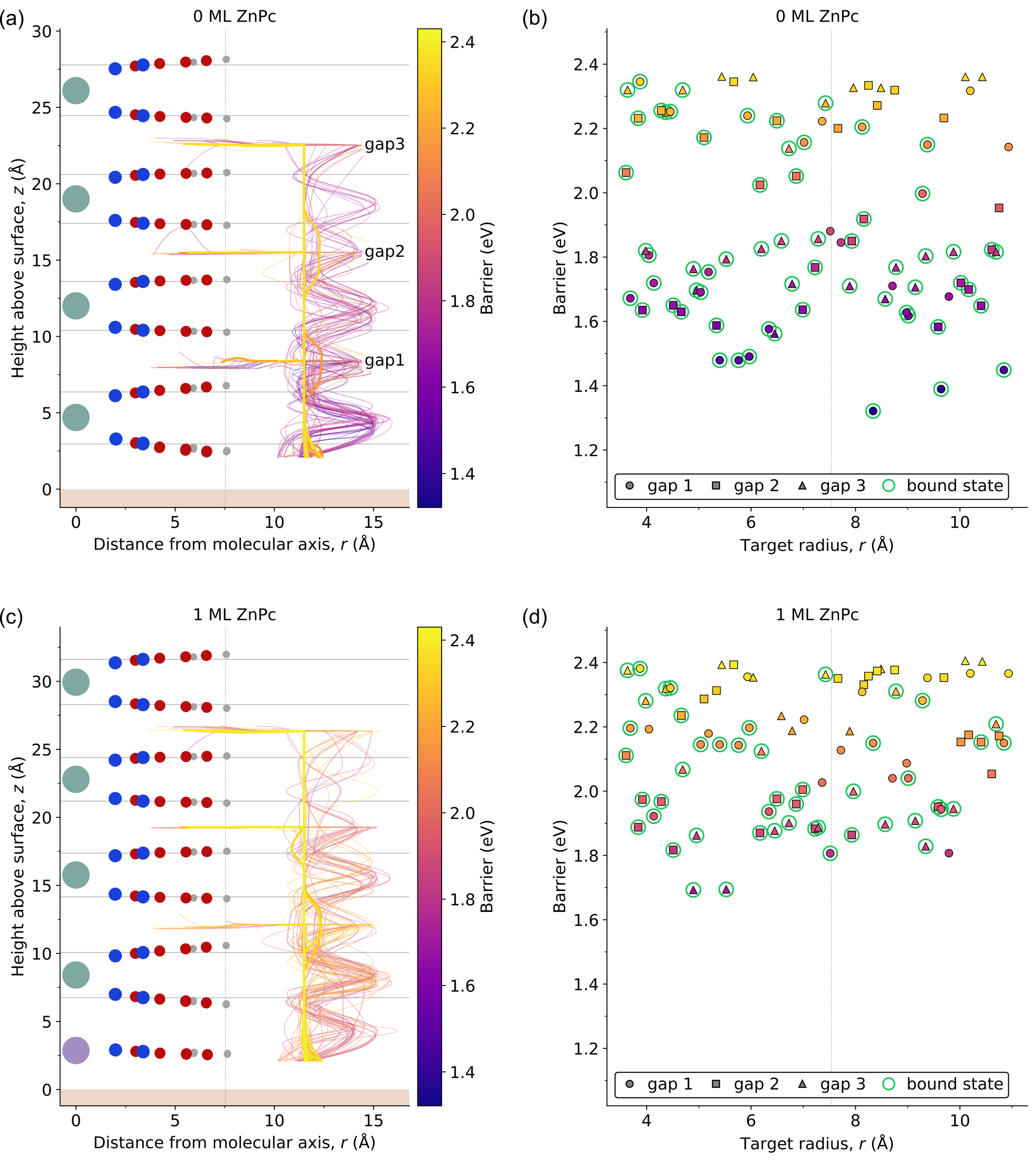}
\caption{\textbf{Cu climbing paths and barriers next to a [YPc2]4 column on Cu(111) with 0 and 1 ML ZnPc.} In each of 82 scenarios, a Cu adatom starts on Cu(111) 11.5 Å from the column axis. It climbs vertically to a gap, then moves horizontally into it, towards the axis, until it reaches the target radius. A gap is the space between two stacked YPc2 molecules, numbered 1–3 from the bottom. The target radius r is the Cu's final distance from the column axis inside the gap. The barrier is the highest energy along the relaxed path relative to the start (MACE-OMAT-0 + D3). a, c, Relaxed Cu paths for 0 ML (a) and 1 ML (c) ZnPc: height z above the Cu surface against distance r from the axis, colored by barrier. Thick lines are continuous paths. Thin faint lines are paths in which the Cu hops sideways onto a molecular rim and back. Behind the paths, the atoms of the column are plotted at their distance from the axis (Cu orange, Y teal, Zn violet, N blue, C red, H gray). Gray horizontal lines mark the N planes of the YPc2 molecules, and the brown band is the Cu surface. The dotted vertical line marks the molecular rim (r = 7.54 Å). b, d, Barrier against target radius for 0 ML (b) and 1 ML (d). Marker shape gives the gap, and a green ring marks paths with a bound state, a point along the path more than 0.05 eV below the start. The dotted vertical line is the molecular rim.}
\label{figS4}
\end{figure*}

\begin{figure*}[htbp]
\hspace*{+0.\textwidth}
\centering
\includegraphics[width=0.9\linewidth]{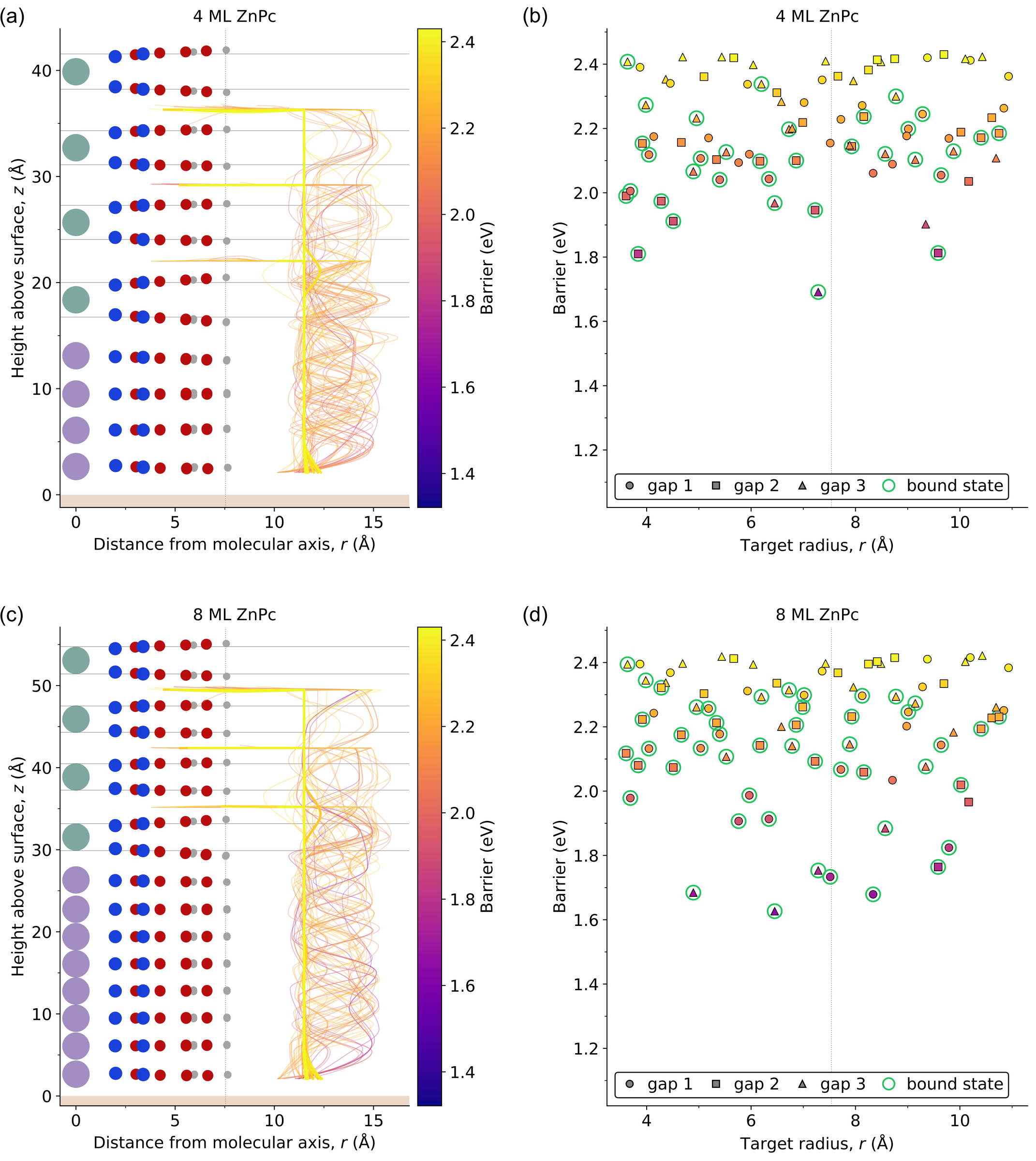}
\caption{\textbf{Cu climbing paths and barriers with 4 and 8 ML ZnPc.} Same scenarios, definitions and color scale as Figure~\ref{figS4}. a, c, Relaxed Cu paths for 4 ML (a) and 8 ML (c) ZnPc, with the column atoms, N planes, Cu surface and molecular rim (dotted line) drawn as in Figure~\ref{figS4}. b, d, Barrier against target radius for 4 ML (b) and 8 ML (d). Marker shape gives the gap, a green ring marks a bound state, and the dotted vertical line is the molecular rim.}
\label{figS5}
\end{figure*}

All climbing paths tested in this work (the 82 tests) are presented in Figure~\ref{figS4}(a,c) and Figure~\ref{figS5}(a,c). Here, the color represents the energy barrier. Moreover, Figure~\ref{figS4}(b,d) and Figure~\ref{figS5}(b,d) show the energy barrier versus the target radius, which is the final position of the Cu adatom measured from the molecular axis (dashed vertical gray line in Figure~\ref{figS5}(a,b)).

\vspace{2cm}

\vspace{2cm}

\vspace{2cm}

\vspace{2cm}

\section{NEB Barriers}\label{si.barriers}
\begin{figure*}[htbp]
\hspace*{+0.\textwidth}
\centering
\includegraphics[width=0.75\linewidth]{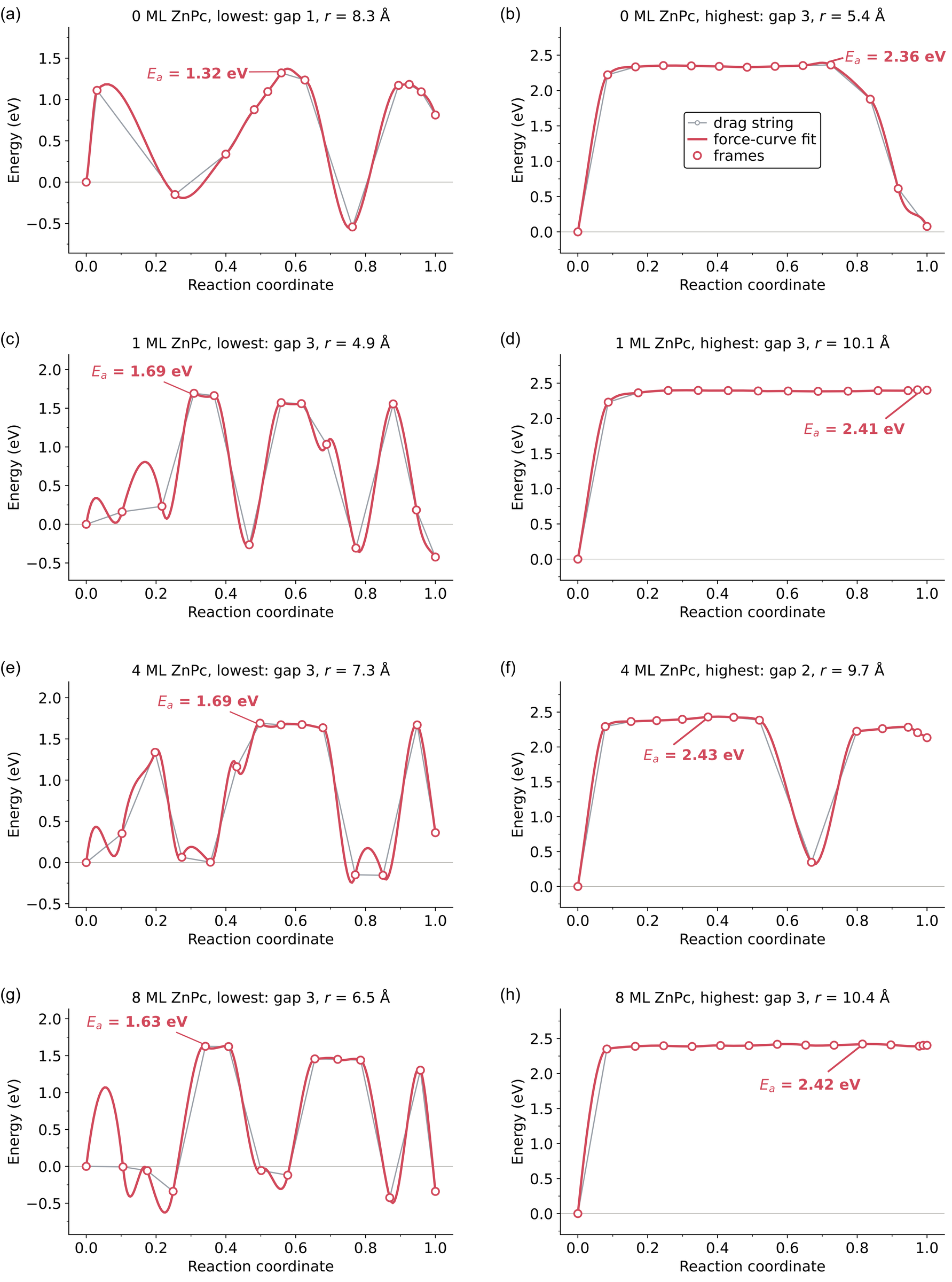}
\label{fig:si_lowest_highest_barrier}
\caption{\textbf{Lowest- and highest-barrier climbs.} Energy along the path relative to the start, for the lowest-barrier (a, c, e, g) and highest-barrier (b, d, f, h) scenario of each system (0, 1, 4 and 8 ML ZnPc). Circles are the relaxed frames along the path. The gray line joins them, and the red line is a force-curve fit: a smooth curve through the frames that uses both the energy and the force along the path at each frame. The reaction coordinate is the path length from start (0) to final site (1). $E_a$ is the barrier, and the gray horizontal line marks the energy of the start. The lowest-barrier paths dip below the start energy several times, where the Cu passes through bound sites on the molecular rims. The highest-barrier paths rise steeply in the first part of the climb and stay on a flat plateau into the gap.}
\label{figS6}
\end{figure*}

Details on the lowest and higher energy paths are shown in Figure~\ref{figS6}.

\end{document}